\documentclass[11pt,a4paper]{article}
\usepackage[T1]{fontenc}
\usepackage{lmodern}
\usepackage{amsmath}
\usepackage{amssymb}
\usepackage{geometry}
\usepackage{latexsym}
\usepackage{multicol}
\usepackage{graphicx}
\usepackage{bm}
\usepackage{tikz}
\usepackage{appendix}
\usetikzlibrary{shapes.geometric, arrows}
\usepackage{cite}
\usetikzlibrary{trees}
\usepackage{varwidth}
\usepackage{pifont}
\usepackage{cancel}
\usepackage{centernot}
\usepackage{mathtools}
\usepackage[utf8]{inputenc}
\usepackage{longtable}
\usepackage{float}
\usepackage{simpler-wick}
\usepackage{xcolor}
\newcommand{\delp}[1][]{\partial_+^{#1}}
\newcommand{\delb}[1][]{{\bar{\partial}^{#1}}}
\newcommand{\del}[1][]{\partial^{#1}}
\newcommand{\delm}[1][]{{\partial}^{#1}_-}
\newcommand{\invdel}[1][]{\frac{1}{\partial_-^{#1}}}

\def \hb {\bar{h}}
\def\k{\kappa}

\def \ndt {\noindent}
\def\bea{\begin{eqnarray}}
\def\eea{\end{eqnarray}}
\def \nn{\nonumber}
\allowdisplaybreaks[1]
\date{}
\begin{document}
	\begin{titlepage}
		\begin{flushright}
			{\small $\,$}
		\end{flushright}
		\vskip 1cm
		\vskip 1cm
		\centerline{\Large{\bf{Quadratic Form Structures in Yang-Mills Theories and Gravity}}}
		\vskip 0.3 cm
		\centerline{Sudarshan Ananth$^{\,\dagger}$ and Nipun Bhave$^{\,*}$}
		\vskip 0.3cm
		\centerline{\it {$^{\,\dagger}$Indian Institute of Science Education and Research}}
		\centerline{\it {Pune 411008, India}}
		\vskip 0.2cm
		\centerline{\it {$^{\,*}$Institute for Theoretical Physics, Leibniz University Hannover}}
		\centerline{\it {Appelstra{\ss}e 2, 30167 Hannover, Germany}}
		\vskip 1.5cm
		\centerline{\bf {Abstract}}
		\vskip .4cm
		\ndt The remarkable relations between Yang-Mills theories and gravity motivate the search for common structures in their Hamiltonians. One such structure emerges in the light-cone formulation: the full interacting Hamiltonian of four-dimensional pure Yang-Mills theory can be written as the product of an operator with its complex conjugate, the operator differing from the free transverse derivative only at first order in the coupling. A similar quadratic form describes gravity through quartic order. We investigate the generality of this structure with respect to spacetime dimension and supersymmetry. In six dimensions, we obtain a quaternionic formulation for Yang-Mills theory that generalizes the four-dimensional quadratic form structure. In higher dimensions, we construct sums of complex squares, equivalent to the original Yang-Mills Hamiltonian up to topological terms. We establish quadratic forms for four-dimensional $\mathcal{N}=1,2$ super Yang-Mills theories without invoking an inside-out constraint. For gravity, we formulate a criterion for extending the quadratic form beyond quartic order.
		\vskip .5cm
		\vfill
	\end{titlepage}

\section{Introduction}

\ndt The Hamiltonian of a free field theory is quadratic in the physical fields, and it is natural to ask what survives of this structure when interactions are switched on. In four dimensions, in the light-cone gauge, the interacting Hamiltonian of pure Yang-Mills theory, with its non-local cubic and quartic vertices, can be written as the product of a single operator with its complex conjugate, where the operator differs from the free transverse derivative only at first order in the coupling~\cite{ABM}. A similar structure holds for $\mathcal{N}=4$ super Yang-Mills theory, where the operators are the dynamical supersymmetry variations of the superfield~\cite{ABKR}, and for pure gravity and $\mathcal{N}=8$ supergravity, where it has been established through the first two orders in the gravitational coupling~\cite{ABHS,ABMMS}. In pure Yang-Mills theory, this exact quadratic form makes the light-cone energy manifestly non-negative, with all interactions encoded in a deformation of the free derivative rather than in a list of vertices. We refer to a Hamiltonian of this type as a quadratic form.

\vskip 0.3cm
\ndt There are several physical motivations for studying this structure. The first is the relation between gauge theory and gravity. Gravity amplitudes can be constructed from products of gauge-theory amplitudes or of their kinematic numerators~\cite{KLT,BCJ,BCJ2010,BCJReview}, a relation that has been explored at the level of the light-cone Lagrangian~\cite{AnanthTheisen} and through homotopy-algebra formulations~\cite{HohmZwiebach,Reiterer,BorstenEtAl,DJP,BCDH}. In the quadratic form of pure gravity the square-root operator carries a single transverse derivative, through the order at which it is known, exactly as in Yang-Mills theory. It is natural to ask whether these operators encode aspects of the gauge-gravity relation at the level of the Hamiltonian.

\vskip 0.3cm
\ndt The second motivation is the perturbative behavior of the maximally supersymmetric theories. The $\mathcal{N}=4$ Yang-Mills theory is ultraviolet finite~\cite{Mandelstam,Brink:1982wv}, while the ultraviolet behavior of $\mathcal{N}=8$ supergravity~\cite{CremmerJulia1,CremmerJulia2} is considerably better than power counting suggests~\cite{Bern5Loop}, a behavior often discussed in connection with its exceptional symmetries~\cite{HohmSamtleben1,Ananth:2025ubx}. In the maximal theories the quadratic form is tied to dynamical supersymmetry. Asking which aspects of the construction survive with less supersymmetry may help to separate properties special to the maximal theories from those shared by a broader class of theories.

\vskip 0.3cm
\ndt The third is the possibility of transformations that map interacting theories onto free ones. The compact form of the square-root operators is reminiscent of the Nicolai maps, which have recently been studied in the light-cone formulation of supersymmetric Yang-Mills theories~\cite{BhavePant,ALMNPP,LechtenfeldLC}. Whether quadratic forms provide a systematic starting point for such maps is an open question. Related approaches exploiting field transformations in the light-cone formulation include the MHV Lagrangian constructions~\cite{GorskyRosly,Mansfield,EttleMorris}, in which a transformation of the field variables absorbs the self-dual interactions into a free kinetic term. The relation between those transformations and the square-root operators considered here is not explored in this paper.

\vskip 0.3cm
\ndt The light-cone formulation is well suited to these questions because it works directly with the physical degrees of freedom. It introduces non-localities along the longitudinal direction, but it often reveals structure in the interaction vertices that is less transparent in covariant formulations. We note that the quadratic form is a property of the light-cone Hamiltonian in a given choice of variables, and we make no claim that it is invariant under field redefinitions.

\vskip 0.3cm
\ndt In this paper we investigate three aspects of the quadratic form property. The first concerns the dimension of spacetime. Earlier work found that the single quadratic form of pure Yang-Mills theory, expressed in helicity variables, appears to be special to four dimensions, while a corresponding structure was found for the maximally supersymmetric theory in four~\cite{ABKR} and ten dimensions~\cite{ABM}. In any dimension the Hamiltonian is a sum of squares, since it consists of an electric-type and a magnetic-type contribution. The question is therefore whether these squares can be reorganized into products of complex derivative-like operators that are local in transverse space and terminate at first order in the coupling. We find that, in six dimensions, the four-dimensional quadratic form works by replacing the complex helicity variables with $2\times 2$ complex matrices of quaternionic form. We then discuss the construction of the quadratic form in helicity-like variables in higher dimensions.

\vskip 0.3cm
\ndt The second concerns supersymmetry. We show that the four-dimensional $\mathcal{N}=1$ and $\mathcal{N}=2$ theories also admit quadratic form Hamiltonians in light-cone superspace, and we compare their square-root superfields with those of the $\mathcal{N}=4$ theory, where the operators are dynamical supersymmetry variations, in order to clarify what singles out the maximal case.

\vskip 0.3cm
\ndt The third concerns gravity beyond the order at which the quadratic form is known. The vertices become increasingly complicated, and a direct order-by-order construction is impractical. We formulate a criterion for the existence of the quadratic form at quintic order, and we show that in a three-dimensional reduction, where the transverse derivative structure is simpler, the quadratic form can be constructed recursively under suitable locality assumptions. We also show that, if a quadratic form with a local square-root operator exists, the helicity structure of the vertices fixes its schematic form to all orders in the coupling. Whether such a form exists for the full four-dimensional theory remains open.

\vskip 0.3cm
\ndt The paper is organized as follows. Section~2 is devoted to Yang-Mills theory: after recalling the quadratic form in four dimensions, Section~2.1 extends the discussion to higher dimensions: Section~2.1.1 goes beyond the helicity basis, and Section~2.1.2 generalizes the helicity variables to six and higher dimensions. Section~3 turns to the non-maximal supersymmetric theories in four dimensions, and Section~4 to gravity. Appendices~A and~B provide the arbitrary-dimension proof and the matching of the $\mathcal{N}=2$ and $\mathcal{N}=1$ superspace Hamiltonians, respectively.

\section{Quadratic forms in Yang-Mills theory}

\ndt The Lagrangian for an $SU(N)$ Yang-Mills theory in $d=4$ Minkowski spacetime is
\begin{equation}
\mathcal{L} = -\frac{1}{4} F_{\mu\nu}^{a} F^{\mu\nu a},
\qquad
F_{\mu\nu}^{a} = \partial_{\mu} A_{\nu}^{a} - \partial_{\nu} A_{\mu}^{a} + g f^{abc} A_{\mu}^{b} A_{\nu}^{c}.
\end{equation}
The light-cone coordinates are $x^{\pm}=\frac{1}{\sqrt{2}}(x^{0}\pm x^{3})$, with $x^+$ playing the role of time. The transverse coordinates are $x_i$ ($i=1,2$) with corresponding derivatives $\del_{\pm}$ and $\del_i$. 

\vskip 0.3cm
\ndt The metric has signature ($-,+,+,+$), and we choose the light-cone gauge $A_{-}^{a}=0$. In this gauge, $A_{+}^{a}$ has no time derivatives and can be eliminated through its constraint equation,\footnote{\ndt The inverse light-cone derivative $\invdel$ is defined using the Mandelstam prescription~\cite{Mandelstam}.}
\begin{equation}
A_{+}^{a} = \invdel(\partial_i A_i^{a}) + g f^{abc}\invdel[2]\bigl(A_i^{b}\delm A_i^{c}\bigr),
\label{eq:Aplus_constraint}
\end{equation}
where $i=1,2$. Combining the two physical transverse polarizations into complex helicity variables $A^{a}=\frac{1}{\sqrt{2}}(A_1^{a}+iA_2^{a})$, $\bar{A}^{a}=\frac{1}{\sqrt{2}}(A_1^{a}-iA_2^{a})$ and derivatives $\del=\frac{1}{\sqrt{2}}(\partial_1+i\partial_2)$, $\delb=\frac{1}{\sqrt{2}}(\partial_1-i\partial_2)$, the light-cone Lagrangian takes the form
\begin{align}
\mathcal{L} &= \bar{A}^{a}\Box A^{a} - 2g f^{abc}\left(\frac{\delb}{\delm}A^{a}\,\delm\bar{A}^{b}\,A^{c} + \frac{\del}{\delm}\bar{A}^{a}\,\delm A^{b}\,\bar{A}^{c}\right) \nn \\
&\quad - 2g^2 f^{abc} f^{ade}\invdel\bigl(\delm A^{b}\bar{A}^{c}\bigr)\invdel\bigl(\delm\bar{A}^{d}A^{e}\bigr),
\label{eq:4d_LC_L}
\end{align}
with $\Box = -2\delp\delm + 2\del\delb$.

\vskip 0.3cm
\ndt The corresponding Hamiltonian $\mathcal{H}$ can be written as a single quadratic form~\cite{ABM}
\begin{equation}
\mathcal{H} = 2\int d^{3}x\,\mathcal{D}\bar{A}^{a}\,\bar{\mathcal{D}}A^{a},
\qquad
\bar{\mathcal{D}}A^{a} = \delb A^{a} + g f^{abc}\invdel\bigl(\bar{A}^{b}\delm A^{c}\bigr),
\label{eq:4d_qf}
\end{equation}
where $\mathcal{D}\bar{A}^{a}$ is the complex conjugate of $\bar{\mathcal{D}}A^{a}$. Notice that this form makes the light-cone energy manifestly non-negative, involves no inverse transverse derivatives, and terminates at first order in $g$.

\subsection{Yang-Mills theories in $d>4$}
\subsubsection{Beyond the helicity basis and higher dimensions}

\ndt The compact form \eqref{eq:4d_qf} raises the question of whether the light-cone Hamiltonian can be expressed as a quadratic form in a non-helicity basis, and whether this extends to higher dimensions. In the following, we test this claim in $d$ spacetime dimensions with $d-2$ real transverse coordinates $x_i$ ($i=1,\ldots,d-2$). Imposing $A_{-}^{a}=0$ and eliminating $A_{+}^{a}$ via \eqref{eq:Aplus_constraint} (now summed over $i=1,\ldots,d-2$) yields the light-cone Hamiltonian
\begin{align}
\mathcal{H} &= \int d^{d-1}x \Bigg[ \frac{1}{2}(\partial_i A_j^{a})^2 + g f^{abc}\left(\frac{\partial_i}{\delm}A_i^{a}\,\delm A_j^{b}\,A_j^{c} + \partial_i A_j^{a}\,A_i^{b}\,A_j^{c}\right) \nn \\
&\quad + g^2 f^{abc} f^{ade}\left(\frac{1}{4} A_i^{b} A_j^{c} A_i^{d} A_j^{e} + \frac{1}{2}\invdel\bigl(\delm A_i^{b} A_i^{c}\bigr)\invdel\bigl(\delm A_j^{d} A_j^{e}\bigr)\right) \Bigg].
\label{eq:arb_d_ym_H}
\end{align}

\vskip 0.3cm
\ndt Equation~\eqref{eq:arb_d_ym_H} can be written in real $SO(d-2)$-covariant variables as 
\begin{equation}
\mathcal{H} = \frac{1}{2}\int d^{d-1}x\left[\bigl(\partial_i A_i^{a} - g S^{a}\bigr)^{2} + \frac{1}{2}F_{ij}^{a} F_{ij}^{a}\right],
\label{eq:cov_sum_squares}
\end{equation}
where $S^{a} \equiv f^{abc}\invdel(\delm A_k^{b}A_k^{c})$ and $F_{ij}^{a} = \partial_i A_j^{a} - \partial_j A_i^{a} + g M_{ij}^{a}$ with $M_{ij}^{a} \equiv f^{abc} A_i^{b} A_j^{c}$. In $d=4$, the two terms in \eqref{eq:cov_sum_squares} combine into a single term \eqref{eq:4d_qf} (the interacting theory is obtained by replacing free derivatives by the new derivatives $\delb A^{a}\rightarrow \bar{\mathcal{D}}A^{a}$).

\vskip 0.3cm
\ndt One can ask whether \eqref{eq:arb_d_ym_H} in a general (non-helicity) basis can be written directly by deforming $\partial_i A_j^{a} \to \mathcal{D}_i A_j^{a}$ as in \eqref{eq:4d_qf}. We propose that
\begin{equation}
\mathcal{H} = \frac{1}{2}\int d^{d-1}x\,\bigl(\mathcal{D}_i A_j^{a}\bigr)\bigl(\mathcal{D}_i A_j^{a}\bigr),
\label{eq:H_trial}
\end{equation}
with 
\begin{equation}
\mathcal{D}_i A_j^{a}(x) = \partial_i A_j^{a}(x) + g\int d^{d-2}y\Bigl[\partial_i\partial_j C^{T}(x-y)\,S^{a}(x') - \partial_i\partial_k C^{T}(x-y)\,M_{kj}^{a}(x')\Bigr]
\label{eq:basis_indep_D}
\end{equation}
and $x'=(x^{+},x^{-},y_1,\ldots,y_{d-2})$\footnote{Similar variables were proposed in \cite{BhavePant} for writing $\mathcal{D}\bar{A}^a$ as a map between the helicity states $A^a,\bar{A}^a$ and $A'^{a},\bar{A}'^{a}$.}. Here the generalized derivative is defined using the transverse Green's function $\partial_k\partial_k C^{T}(x-y) = -\delta^{d-2}(x-y)$ (assuming standard vanishing boundary conditions and no zero modes). Unlike the helicity-basis expression \eqref{eq:4d_qf}, notice that \eqref{eq:basis_indep_D} is non-local in transverse space as well as along the light-cone direction.

\vskip 0.3cm
\ndt We test this ansatz by expanding \eqref{eq:H_trial} order by order in $g$:
\begin{itemize}
\item At $\mathcal{O}(g^0)$, \eqref{eq:H_trial} gives the kinetic term $\frac{1}{2}\int d^{d-1}x\,(\partial_i A_j^{a})^2$ in any dimension.
\item At $\mathcal{O}(g)$, integrating $\partial_i$ by parts lets $\partial_i\partial_i$ act on $C^{T}(x-y)$ to produce $-\delta^{d-2}(x-y)$. This collapses the $y$-integral and yields $g\int d^{d-1}x\,A_j^{a}(\partial_j S^{a} - \partial_k M_{kj}^{a})$, which after one more integration by parts reproduces both cubic vertices in \eqref{eq:arb_d_ym_H} for arbitrary $d$.
\item At $\mathcal{O}(g^2)$, the $S$--$S$ term reproduces the non-local quartic vertex $\frac{g^2}{2}\int d^{d-1}x\,(S^{a})^2$ in any $d$, while the $S$--$M$ term vanishes as it is proportional to $\del_k\del_j M_{kj}^{a}$ ($\del_k\del_j$ is symmetric while $M_{kj}^{a}$ is antisymmetric in $k,j$ due to the color factor $f^{abc}$).
\end{itemize}

\ndt The remaining $M$--$M$ contribution is
\begin{equation}
\mathcal{H}^{(2),M} = \frac{g^2}{2}\int d^{d-1}x\,d^{d-2}y\,\bigl(\partial_k M_{kj}^{a}\bigr)(x)\,C^{T}(x-y)\,\bigl(\partial_l M_{lj}^{a}\bigr)(x').
\label{eq:H_trial_M}
\end{equation}
Examining the index sum in \eqref{eq:H_trial_M} makes it clear why this term reproduces the local quartic vertex $\frac{g^2}{4}\int d^{d-1}x\,M_{ij}^{a} M_{ij}^{a}$ only in four dimensions. To see why, we pass to transverse momentum space with momentum $\vec{p}$ (suppressing the $x^{+}, x^{-}$ dependence), where $\partial_k \to i p_k$ and the transverse Green's function becomes $1/p^2$. Equation~\eqref{eq:H_trial_M} then has the integrand
\begin{equation}
\frac{g^2}{2}\,\frac{p_k p_l}{p^2}\,\tilde{M}_{kj}^{a*}(\vec{p})\,\tilde{M}_{lj}^{a}(\vec{p}).
\label{eq:H_trial_M_mom}
\end{equation}
Since $p_k p_l$ is symmetric, we decompose $\frac{p_k p_l}{p^2}$ into its trace and symmetric traceless parts in the $d-2$ transverse dimensions:
\begin{equation}
\frac{p_k p_l}{p^2} = \frac{1}{d-2}\,\delta_{kl} + \left(\frac{p_k p_l}{p^2} - \frac{1}{d-2}\,\delta_{kl}\right).
\label{eq:pp_decomp}
\end{equation}
Substituting \eqref{eq:pp_decomp} into \eqref{eq:H_trial_M_mom}, the trace part yields a purely local contribution in position space, $\frac{g^2}{2(d-2)}\int d^{d-1}x\,M_{ij}^{a} M_{ij}^{a}$, whose coefficient matches the required $\frac{g^2}{4}$ only in $d=4$. Meanwhile, in $d=4$, antisymmetry implies $\tilde{M}_{kj}^{a*}\tilde{M}_{lj}^{a} = \delta_{kl}|\tilde{M}_{12}^{a}|^2$, so the symmetric traceless part vanishes identically. For $d \ge 5$ the ansatz fails, as the following configuration shows. Take only $M_{12}^{a}=-M_{21}^{a}$ to be non-zero (for example, gauge fields along the directions $1$ and $2$ only, depending on all transverse coordinates). Then \eqref{eq:H_trial_M_mom} reduces to $\frac{g^2}{2}\frac{p_1^2+p_2^2}{p^2}|\tilde{M}_{12}^{a}|^2$, whereas the local quartic vertex requires $\frac{g^2}{2}|\tilde{M}_{12}^{a}|^2$. The difference,
\begin{equation}
\frac{g^2}{2}\,\frac{\sum_{k=3}^{d-2}p_k^2}{p^2}\,|\tilde{M}_{12}^{a}|^2,
\label{eq:M12_mismatch}
\end{equation}
is non-negative and non-zero for generic momenta, so it cannot cancel upon integration. It vanishes identically only for $d=4$, where there are no further transverse directions. Thus, the ansatz \eqref{eq:H_trial} with an $\mathcal{O}(g)$-terminating operator $\mathcal{D}_i A_j^{a}$ reproduces the full Yang-Mills Hamiltonian only in four dimensions.

\vskip 0.3cm
\ndt This analysis clarifies how our results relate to earlier work~\cite{ABM}, which established the quadratic form for four-dimensional pure Yang-Mills theory and for maximally supersymmetric Yang-Mills theory in four and ten dimensions. In a non-helicity basis (Sec.~4.2.1 of~\cite{ABM}), it was noted that the four-dimensional Hamiltonian cannot be written as a single quadratic form in terms of the covariant field strength $F_{ij}^{a}$ alone---an observation rather than a general no-go proof for quadratic forms---while Sec.~4.3 of~\cite{ABM} argued that the pure Yang-Mills quadratic form does not extend to $d>4$. Allowing the transverse Green's function $C^{T}(x-y)$ in \eqref{eq:basis_indep_D} works in four dimensions at the cost of transverse non-locality, while \eqref{eq:M12_mismatch} makes the higher-dimensional obstruction for this ansatz explicit.

\vskip 0.3cm
\ndt There are two natural ways to proceed in higher dimensions. First, one could add $\mathcal{O}(g^2)$ corrections to $\mathcal{D}_i A_j^{a}$ to compensate for the missing terms, potentially extending the operator to higher orders in $g$ (it would be interesting to know whether such an operator remains polynomial and terminates by symmetry). Second, one could work with complex transverse variables that generalize the four-dimensional helicity basis. Here we take the second approach: we first show that it helps to reorganize the terms of~\eqref{eq:cov_sum_squares} into transversely local, $\mathcal{O}(g)$-terminating quaternionic matrix operators in six dimensions. We then discuss how such a construction might be extended to arbitrary dimensions.

\subsubsection{Generalizing helicity variables: six and higher dimensions}

\ndt Consider first $d=6$, where the four transverse directions carry the little group $SO(4)$, whose Lie algebra splits as $\mathfrak{su}(2)_L \oplus \mathfrak{su}(2)_R$. We pair the four real gauge fields into two complex fields
\begin{equation}
B_{(1)}^{a} = \frac{A_1^{a} + i A_2^{a}}{\sqrt{2}}, \qquad B_{(2)}^{a} = \frac{A_3^{a} + i A_4^{a}}{\sqrt{2}},
\end{equation}
along with their complex conjugates $\bar{B}_{(1)}^{a}, \bar{B}_{(2)}^{a}$. The complex derivatives are defined as $\partial_{(1)} = \frac{1}{\sqrt{2}}(\partial_1 + i\partial_2)$, $\partial_{(2)} = \frac{1}{\sqrt{2}}(\partial_3 + i\partial_4)$ (together with their complex conjugates). We use $m,n \in \{1,2\}$ to denote the complex indices and drop the parentheses henceforth.

\vskip 0.3cm
\ndt In this complex transverse basis, the $SO(4)$-invariant inner product of any two transverse vectors $u_i, v_i$ ($i=1,\ldots,4$) is simply $u_i v_i = u_m\bar{v}_m + \bar{u}_m v_m$, so that $A_i^{a} A_i^{a} = 2\bar{B}_m^{a} B_m^{a}$ and $\partial_i\partial_i = 2\partial_m\bar{\partial}_m$.

\vskip 0.3cm
\ndt Denoting the rotation generators in the $(1,2)$ and $(3,4)$ planes by $J_{12}$ and $J_{34}$, the $SU(2)_L \times SU(2)_R$ Cartan generators are $J_3^{L}=\frac{1}{2}(J_{12}+J_{34})$ and $J_3^{R}=\frac{1}{2}(J_{12}-J_{34})$. Under $(J_3^{L}, J_3^{R})$, the physical gauge fields assemble into the $(\mathbf{2},\mathbf{2})$ representation with weights
\begin{equation}
B_1^{a}:\,\bigl(+\tfrac{1}{2},+\tfrac{1}{2}\bigr), \quad
\bar{B}_1^{a}:\,\bigl(-\tfrac{1}{2},-\tfrac{1}{2}\bigr), \quad
B_2^{a}:\,\bigl(+\tfrac{1}{2},-\tfrac{1}{2}\bigr), \quad
\bar{B}_2^{a}:\,\bigl(-\tfrac{1}{2},+\tfrac{1}{2}\bigr).
\end{equation}

\vskip 0.3cm
\ndt Substituting these variables into \eqref{eq:arb_d_ym_H}, integrating by parts in the cubic terms, and applying the Jacobi identity to the local quartic term yields the six-dimensional light-cone Hamiltonian in $(B_m^{a}, \bar{B}_m^{a})$ variables
\begin{align}
\mathcal{H}_{6\mathrm{D}} &= \int d^{5}x \Bigg[ -2\bar{B}_n^{a}\partial_m\bar{\partial}_m B_n^{a} + 2g f^{abc}\left(\frac{\partial_m}{\delm}\bar{B}_m^{a}\,\delm B_n^{b}\,\bar{B}_n^{c} + \frac{\bar{\partial}_m}{\delm}B_m^{a}\,\delm\bar{B}_n^{b}\,B_n^{c}\right) \nn \\
&\quad + 2g f^{abc}\bigl(\partial_m B_n^{a}\,\bar{B}_m^{b}\bar{B}_n^{c} + \bar{\partial}_m\bar{B}_n^{a}\,B_m^{b}B_n^{c}\bigr) \nn \\
&\quad + 2g^2 f^{abc} f^{ade}\invdel\bigl(\delm B_m^{b}\bar{B}_m^{c}\bigr)\invdel\bigl(\delm\bar{B}_n^{d} B_n^{e}\bigr) + g^2 f^{abc} f^{ade}\,\bar{B}_m^{b}\bar{B}_n^{c}\,B_m^{d} B_n^{e} \Bigg].
\label{eq:6d_B_H}
\end{align}
This Hamiltonian can be written as
\begin{equation}
\mathcal{H}_{6\mathrm{D}} = 2\int d^{5}x \left( \bar{\mathcal{P}}^{a}\mathcal{P}^{a} + \bar{\mathcal{F}}_{12}^{a} \mathcal{F}_{12}^{a} \right),
\label{eq:6d_qf}
\end{equation}
where
\begin{equation}
\begin{aligned}
\mathcal{P}^{a} &= \partial_m \bar{B}_m^{a} + g f^{abc}\invdel\bigl(B_m^{b}\delm\bar{B}_m^{c}\bigr), \\
\mathcal{F}_{12}^{a} &= \partial_1 B_2^{a} - \partial_2 B_1^{a} + g f^{abc} B_1^{b} B_2^{c},
\end{aligned}
\label{eq:6d_D_F}
\end{equation}
and $\bar{\mathcal{P}}^{a}$, $\bar{\mathcal{F}}_{12}^{a}$ are their complex conjugates. Matching \eqref{eq:6d_qf} to \eqref{eq:6d_B_H} follows directly order by order in $g$:

\begin{itemize}
\item \textbf{Kinetic terms, $\mathcal{O}(g^0)$:} Integrating one transverse derivative by parts in each square gives
\begin{align}
&2\int d^{5}x\,(\bar{\partial}_m B_m^{a})(\partial_n\bar{B}_n^{a}) = -2\int d^{5}x\Bigl(\bar{B}_1^{a}\partial_1\bar{\partial}_1 B_1^{a} + \bar{B}_2^{a}\partial_2\bar{\partial}_2 B_2^{a} + \bar{B}_1^{a}\partial_1\bar{\partial}_2 B_2^{a} + \bar{B}_2^{a}\partial_2\bar{\partial}_1 B_1^{a}\Bigr), \nn \\[4pt]
&2\int d^{5}x\,|\partial_1 B_2^{a}-\partial_2 B_1^{a}|^2 = -2\int d^{5}x\Bigl(\bar{B}_2^{a}\partial_1\bar{\partial}_1 B_2^{a} + \bar{B}_1^{a}\partial_2\bar{\partial}_2 B_1^{a} - \bar{B}_2^{a}\partial_2\bar{\partial}_1 B_1^{a} - \bar{B}_1^{a}\partial_1\bar{\partial}_2 B_2^{a}\Bigr). \nn
\end{align}
Adding the two lines cancels the mixed terms and leaves $-2\int d^{5}x\,\bar{B}_n^{a}\partial_m\bar{\partial}_m B_n^{a}$.

\item \textbf{Cubic terms, $\mathcal{O}(g)$:} The $\mathcal{O}(g)$ terms of $2\bar{\mathcal{P}}^{a}\mathcal{P}^{a}$ produce the non-local cubic vertices of \eqref{eq:6d_B_H} after integrating $\invdel$ by parts and swapping $b \leftrightarrow c$ (via $f^{acb}=-f^{abc}$). Similarly, the $\mathcal{O}(g)$ terms of $2\bar{\mathcal{F}}_{12}^{a}\mathcal{F}_{12}^{a}$ match, after swapping $b \leftrightarrow c$, the local cubic vertex $2g f^{abc}\int d^{5}x\bigl(\partial_m B_n^{a}\bar{B}_m^{b}\bar{B}_n^{c} + \mathrm{c.c.}\bigr)$.

\item \textbf{Quartic terms, $\mathcal{O}(g^2)$:} The $\mathcal{O}(g^2)$ piece of $2\bar{\mathcal{P}}^{a}\mathcal{P}^{a}$ matches the non-local quartic term in \eqref{eq:6d_B_H} upon swapping $b \leftrightarrow c$ and $d \leftrightarrow e$. For the local quartic sum in \eqref{eq:6d_B_H}, the $m=n$ terms vanish by antisymmetry of $f^{abc}$, while the $(m,n)=(1,2)$ and $(2,1)$ terms are equal after relabeling, giving $2g^2 f^{abc}f^{ade}\int d^{5}x\,\bar{B}_1^{b}\bar{B}_2^{c}B_1^{d}B_2^{e}$---which matches the $\mathcal{O}(g^2)$ piece of $2\bar{\mathcal{F}}_{12}^{a}\mathcal{F}_{12}^{a}$.
\end{itemize}

\ndt Remarkably, the two terms in \eqref{eq:6d_qf} can be packaged as the trace of a $2 \times 2$ matrix, closely mirroring the four-dimensional structure \eqref{eq:4d_qf}. We assemble the four transverse degrees of freedom and derivatives into the $2 \times 2$ matrices
\begin{equation}
\mathbf{A}^{a} = \begin{pmatrix} B_1^{a} & -\bar{B}_2^{a} \\ B_2^{a} & \bar{B}_1^{a} \end{pmatrix},
\qquad
\boldsymbol{\partial} = \begin{pmatrix} \partial_1 & -\bar{\partial}_2 \\ \partial_2 & \bar{\partial}_1 \end{pmatrix},
\label{eq:6d_matrices}
\end{equation}
which map the four-vector $A_i^{a}$ to a bi-spinor via
\begin{equation}
\mathbf{A}^{a} = \frac{1}{\sqrt{2}}\sum_{i=1}^{4} A_i^{a}\,\tau_i,
\end{equation}
where the four $2 \times 2$ matrices $\tau_i$ ($i=1,\ldots,4$) are given in terms of the standard Pauli matrices $\sigma_1, \sigma_2, \sigma_3$ by
\begin{equation}
\begin{aligned}
\tau_1 &= \mathbf{1}_2 = \begin{pmatrix} 1 & 0 \\ 0 & 1 \end{pmatrix}, &
\tau_2 &= i\sigma_3 = \begin{pmatrix} i & 0 \\ 0 & -i \end{pmatrix}, \\[6pt]
\tau_3 &= -i\sigma_2 = \begin{pmatrix} 0 & -1 \\ 1 & 0 \end{pmatrix}, &
\tau_4 &= i\sigma_1 = \begin{pmatrix} 0 & i \\ i & 0 \end{pmatrix},
\end{aligned}
\end{equation}
and satisfy $\tau_i^{\dagger}\tau_j + \tau_j^{\dagger}\tau_i = 2\delta_{ij}\mathbf{1}_2$. It is evident that $\text{det}(\mathbf{A}^a)=B^a_m\bar{B}^a_m$ and $\text{det}(\boldsymbol{\partial})=\del_m\bar{\del}_m$. We define the matrix operator
\begin{equation}
\overline{\boldsymbol{\mathcal{D}}}\mathbf{A}^{a} \equiv \boldsymbol{\partial}^{\dagger}\mathbf{A}^{a} + g f^{abc}\invdel\bigl(\mathbf{A}^{b\dagger}\delm\mathbf{A}^{c}\bigr),
\label{eq:6d_matrix_D}
\end{equation}
where $\dagger$ denotes matrix transpose combined with complex conjugation. Multiplying out \eqref{eq:6d_matrix_D}, the diagonal entries yield $\bar{\mathcal{P}}^{a}$ and $\mathcal{P}^{a}$ directly, while the off-diagonal entries produce $\mathcal{F}_{12}^a$ and its conjugate
\begin{equation}
\overline{\boldsymbol{\mathcal{D}}}\mathbf{A}^{a} = \begin{pmatrix} \bar{\mathcal{P}}^{a} & -\bar{\mathcal{F}}_{12}^{a} \\ \mathcal{F}_{12}^{a} & \mathcal{P}^{a} \end{pmatrix}.
\label{6dcovariant}
\end{equation}
The six-dimensional Hamiltonian \eqref{eq:6d_qf} can therefore be expressed as
\begin{equation}
\mathcal{H}_{6\mathrm{D}} = \int d^{5}x\,\mathrm{Tr}\!\left[\bigl(\overline{\boldsymbol{\mathcal{D}}}\mathbf{A}^{a}\bigr)^{\dagger}\bigl(\overline{\boldsymbol{\mathcal{D}}}\mathbf{A}^{a}\bigr)\right] = 2\int d^{5}x\left(\bar{\mathcal{P}}^{a}\mathcal{P}^{a} + \bar{\mathcal{F}}_{12}^{a} \mathcal{F}_{12}^{a}\right).
\label{eq:6d_matrix_qf}
\end{equation}

\vskip 0.3cm
\ndt The matrix \eqref{6dcovariant} has a transparent interpretation in real variables. Define
\begin{equation}
X^{a}=\partial_{i}A_{i}^{a}-gS^{a},\qquad
Y^{a}=F_{12}^{a}+F_{34}^{a},\qquad
Z^{a}=F_{13}^{a}-F_{24}^{a},\qquad
W^{a}=F_{14}^{a}+F_{23}^{a},
\end{equation}
so that $2\mathcal{P}^{a}=X^{a}-iY^{a}$ and $2\mathcal{F}_{12}^{a}=Z^{a}+iW^{a}$. Then
\begin{equation}
\overline{\boldsymbol{\mathcal{D}}}\mathbf{A}^{a}
=\frac{1}{2}\begin{pmatrix} X^{a}+iY^{a} & -Z^{a}+iW^{a} \\ Z^{a}+iW^{a} & X^{a}-iY^{a}\end{pmatrix}
=\frac{1}{2}\bigl(X^{a}\tau_{1}+Y^{a}\tau_{2}+Z^{a}\tau_{3}+W^{a}\tau_{4}\bigr),
\end{equation}
and $\mathcal{H}_{6\mathrm{D}}=\frac{1}{2}\int d^{5}x\,\bigl[(X^{a})^{2}+(Y^{a})^{2}+(Z^{a})^{2}+(W^{a})^{2}\bigr]$. The real quaternionic component thus carries the longitudinal constraint contribution, while the three imaginary components are precisely the self-dual projection of the transverse field strength. The six-dimensional quadratic form is therefore a Bogomolny-type completion of the Yang-Mills energy, and it differs from the real-variable form \eqref{eq:cov_sum_squares} by a topological term (see Appendix~\ref{app:allN_proof}). The self-dual decomposition of the curvature is familiar; what the matrix form adds is that, together with the constraint term, it assembles into a single quaternionic deformation of the free derivative, mirroring the four-dimensional structure \eqref{eq:4d_qf}.

\vskip 0.3cm
\ndt The $2 \times 2$ matrix $\mathbf{A}^{a}$ in \eqref{eq:6d_matrices} can in fact be written directly as a quaternion since the Pauli matrices (multiplied by $i$) satisfy the algebra of the imaginary quaternion units. Together with $d=3$ ($\mathbb{R}$) and $d=4$ ($\mathbb{C}$), this points to the normed division-algebra sequence $d=3,4,6,10$, making it worthwhile to investigate whether the ten-dimensional Hamiltonian admits an analogous form in terms of octonions~\cite{GunaydinGursey,GunaydinSierraTownsend,KugoTownsend,BaezOctonions,BaezHuerta1,BaezHuerta2,ABDHN}.

\vskip 0.3cm
\ndt Beyond six dimensions, the quadratic form \eqref{eq:6d_qf} generalizes to any even dimension $d=2N+2$. Pairing the $2N$ transverse fields into $N$ complex fields $B_{(m)}^{a}=\frac{1}{\sqrt{2}}(A_{2m-1}^{a}+iA_{2m}^{a})$ and derivatives $\partial_{(m)}=\frac{1}{\sqrt{2}}(\partial_{2m-1}+i\partial_{2m})$ ($m,n=1,\ldots,N$, dropping parentheses as before), the Hamiltonian takes the form
\begin{equation}
\mathcal{H}_{2N+2} = 2\int d^{2N+1}x \left( \bar{\mathcal{P}}^{a}\mathcal{P}^{a} + \sum_{1 \le m < n \le N} \bar{\mathcal{F}}_{mn}^{a} \mathcal{F}_{mn}^{a} \right),
\label{eq:even_d_qf}
\end{equation}
with $\mathcal{P}^{a}$ as in \eqref{eq:6d_D_F} (summed over $m=1,\ldots,N$) and $\mathcal{F}_{mn}^{a} = \partial_m B_n^{a} - \partial_n B_m^{a} + g f^{abc} B_m^{b} B_n^{c}$. An analytic proof of \eqref{eq:even_d_qf} for arbitrary $N \ge 2$ and any compact gauge group (with standard vanishing boundary conditions) is given in Appendix~\ref{app:allN_proof}, where the difference between \eqref{eq:even_d_qf} and \eqref{eq:cov_sum_squares} reduces to a total divergence. Counting real squares (a complex square being two real ones), \eqref{eq:even_d_qf} contains $2+N(N-1)$, whereas \eqref{eq:cov_sum_squares} contains $1+N(2N-1)$, a reduction by $N^2-1$; this reduction is possible precisely because the difference between the two representations is a total divergence, so the two forms agree up to boundary terms. We do not claim minimality. Beyond this economy, \eqref{eq:even_d_qf} retains the complex derivative-like structure of the four-dimensional form, and may serve as a starting point for exploring higher-dimensional matrix formulations. While $\mathcal{O}(g)$-terminating operators already appear in the real-variable form \eqref{eq:cov_sum_squares}, the quadratic form \eqref{eq:6d_matrix_qf} in six dimensions works in a similar manner to the four-dimensional case, replacing the free transverse derivatives with derivative-like matrix operators. It would be interesting to investigate whether the six-dimensional matrix construction generalizes to higher dimensions starting from \eqref{eq:even_d_qf} using transverse Clifford matrices.

\vskip 0.3cm
\ndt Finally, the same construction extends cleanly to any odd dimension $d=2N+1$. Dropping the final transverse direction ($A_{2N}^{a}=0$, $\partial_{2N}=0$) sets the last pair real, $B_{(N)}^{a}=\bar{B}_{(N)}^{a}=\frac{1}{\sqrt{2}}A_{2N-1}^{a}$ and $\partial_{(N)}=\bar{\partial}_{(N)}=\frac{1}{\sqrt{2}}\partial_{2N-1}$, while leaving the structure \eqref{eq:even_d_qf} and the proof in Appendix~\ref{app:allN_proof} unchanged.

\section{Non-Maximal Super Yang-Mills Theories in Four Dimensions}

\ndt We now turn to four-dimensional super Yang-Mills theories in light-cone superspace~\cite{ABKR,BT}, specifically the non-maximal $\mathcal{N}=1$ and $\mathcal{N}=2$ theories. Following the standard light-cone superspace conventions of~\cite{ABKR,BT}, we denote the longitudinal derivative by $\partial^{+} \equiv -\delm$ throughout this section. Because the overall sign and normalization of a superspace integral depend on the Grassmann orientation, we fix the Berezin measures explicitly so that the bosonic sectors of both Hamiltonians below match the sign and normalization of the Yang-Mills Hamiltonian \eqref{eq:4d_qf}
\begin{equation}
\int d^{2}\theta\,(\theta\bar{\theta}) = -1 \quad (\mathcal{N}=1),
\qquad
\int d^{4}\theta\,(\theta^{1}\theta^{2}\bar{\theta}_{1}\bar{\theta}_{2}) = -1 \quad (\mathcal{N}=2).
\label{eq:berezin_conv}
\end{equation}

\subsection{$\mathcal{N}=1$ super Yang-Mills theory}

\ndt In light-cone gauge, the physical degrees of freedom of four-dimensional $\mathcal{N}=1$ super Yang-Mills theory---one complex gauge field $A^{a}$ and one Weyl fermion $\chi^{a}$---are packaged into a chiral superfield
\begin{equation}
\phi^{a}(y) = i A^{a}(y) + \theta\,\bar{\chi}^{a}(y),
\end{equation}
where $y = \bigl(x^{+}, x^{-} - \frac{i}{\sqrt{2}}\theta\bar{\theta}, x, \bar{x}\bigr)$, and $\bar{\phi}^{a}$ is its complex conjugate (with $(\theta\bar{\chi})^{*} = -\bar{\theta}\chi$). The superspace covariant derivatives
\begin{equation}
d = -\frac{\partial}{\partial\bar{\theta}} - \frac{i}{\sqrt{2}}\theta\partial^{+}, \qquad \bar{d} = \frac{\partial}{\partial\theta} + \frac{i}{\sqrt{2}}\bar{\theta}\partial^{+}
\end{equation}
satisfy $\{d,\bar{d}\} = -i\sqrt{2}\,\partial^{+}$, and the superfields obey the chirality conditions $d\phi^{a}=0$ and $\bar{d}\bar{\phi}^{a}=0$.

\vskip 0.3cm
\ndt In chiral light-cone superspace, the four-dimensional $\mathcal{N}=1$ super Yang-Mills Hamiltonian takes the form
\begin{align}
\mathcal{H}_{\mathcal{N}=1} &= \int d^{3}x\,d^{2}\theta \Bigg[ -i\sqrt{2}\,\bar{\phi}^{a}\frac{\del\delb}{\partial^{+}}\phi^{a} + \sqrt{2}\,g f^{abc}\left(\frac{\delb}{\partial^{+}}\phi^{a}\,\phi^{b}\bar{\phi}^{c} + \frac{\del}{\partial^{+}}\bar{\phi}^{a}\,\bar{\phi}^{b}\phi^{c}\right) \nn \\
&\qquad\qquad\qquad - g^2 f^{abc} f^{ade}\frac{1}{\partial^{+}}\bigl(\phi^{b} d\bar{\phi}^{c}\bigr)\frac{1}{\partial^{+}}\bigl(\bar{\phi}^{d}\bar{d}\phi^{e}\bigr) \Bigg].
\label{eq:N1_H}
\end{align}
Expanding \eqref{eq:N1_H} in components with \eqref{eq:berezin_conv} reproduces the light-cone component formulation of $\mathcal{N}=1$ super Yang-Mills theory (see, e.g., Sec.~2 of~\cite{BhavePant}), yielding the pure Yang-Mills Hamiltonian \eqref{eq:4d_qf} together with the canonical fermion kinetic term $-i\sqrt{2}\int d^{3}x\,\chi^{a}\frac{\del\delb}{\partial^{+}}\bar{\chi}^{a}$, gluon-gluino cubic vertices, and quartic interactions. In Appendix~\ref{app:susy_matching}, we verify that \eqref{eq:N1_H} is also obtained consistently via the light-cone superspace truncation procedure of Brink and Tollst\'en~\cite{BT} (see also~\cite{BDKM1,BDKM2}) descending from $\mathcal{N}=4$ through $\mathcal{N}=2$ to $\mathcal{N}=1$. An alternative chiral-superfield formulation with the same nonlocal quartic structure appears in eq.~(2.7) of~\cite{Fu}.

\vskip 0.3cm
\ndt Remarkably, \eqref{eq:N1_H} can be written as a single quadratic form
\begin{equation}
\mathcal{H}_{\mathcal{N}=1} = \int d^{3}x\,d^{2}\theta\,\overline{\mathcal{W}}^{a}\mathcal{W}^{a},
\label{eq:N1_qf}
\end{equation}
in terms of the chiral fermionic superfield
\begin{equation}
\mathcal{W}^{a} = \frac{\del}{\partial^{+}}d\bar{\phi}^{a} - i g f^{abc}\frac{1}{\partial^{+}}\bigl(\phi^{b} d\bar{\phi}^{c}\bigr)
\label{eq:N1_W}
\end{equation}
and its anti-chiral conjugate
\begin{equation}
\overline{\mathcal{W}}^{a} = \frac{\delb}{\partial^{+}}\bar{d}\phi^{a} + i g f^{abc}\frac{1}{\partial^{+}}\bigl(\bar{\phi}^{b}\bar{d}\phi^{c}\bigr).
\end{equation}
To verify \eqref{eq:N1_qf}, note that $d\phi^{b}=0$ allows us to rewrite $\phi^{b}d\bar{\phi}^{c} = d(\phi^{b}\bar{\phi}^{c})$ and similarly $\bar{\phi}^{b}\bar{d}\phi^{c} = \bar{d}(\bar{\phi}^{b}\phi^{c})$. Integrating $d$ and $\bar{d}$ by parts in the $\mathcal{O}(g^0)$ and $\mathcal{O}(g)$ terms and using
\begin{equation}
d\bar{d}\phi^{a} = -i\sqrt{2}\,\partial^{+}\phi^{a}, \qquad \bar{d}d\bar{\phi}^{a} = -i\sqrt{2}\,\partial^{+}\bar{\phi}^{a}
\end{equation}
immediately reproduces the kinetic and cubic terms of \eqref{eq:N1_H}. Anticommuting the two fermionic factors in the $\mathcal{O}(g^2)$ product gives the required quartic term.

\subsection{$\mathcal{N}=2$ super Yang-Mills theory}

\ndt The four-dimensional $\mathcal{N}=2$ super Yang-Mills Hamiltonian is obtained from eq.~(3.4) of Brink and Tollst\'en~\cite{BT} (setting the adjoint Wess-Zumino superfield, denoted $\psi$ in~\cite{BT}, to zero: $\Psi_{\mathrm{WZ}}=0$), which arises by truncating the $\mathcal{N}=4$ theory in light-cone superspace to the $\mathcal{N}=2$ vector multiplet and, as shown in Sec.~4 of~\cite{BT}, is unique within the assumptions of their light-cone super-Poincar\'e construction. In contrast to the $\mathcal{N}=1$ superfield above, the $\mathcal{N}=2$ chiral superfield carries an inverse longitudinal derivative on the gauge and gaugino components
\begin{equation}
\phi^{a}(y) = \frac{1}{2\partial^{+}}A^{a}(y) + \frac{i}{2\partial^{+}}\theta^{m}\bar{\chi}_{m}^{a}(y) + \frac{i}{\sqrt{2}}\theta^{1}\theta^{2}\bar{S}^{a}(y),
\label{eq:N2_superfield}
\end{equation}
where $m=1,2$, $y^{-} = x^{-} - \frac{i}{\sqrt{2}}\theta^{m}\bar{\theta}_{m}$, and $A^{a}$, $\chi^{ma}$, and $S^{a}$ are canonically normalized (the explicit map to the conventions of~\cite{BT} is documented in Appendix~\ref{app:susy_matching}). The chiral superfield obeys $d^{m}\phi^{a}=0$, where the covariant derivatives $d^{m} = -\frac{\partial}{\partial\bar{\theta}_{m}} - \frac{i}{\sqrt{2}}\theta^{m}\partial^{+}$ and $\bar{d}_{m} = \frac{\partial}{\partial\theta^{m}} + \frac{i}{\sqrt{2}}\bar{\theta}_{m}\partial^{+}$ satisfy $\{d^{m},\bar{d}_{n}\} = -i\sqrt{2}\,\delta^{m}_{n}\partial^{+}$. Defining $d^{2}=\epsilon_{mn}d^{m}d^{n}$ and $\bar{d}^{2}=\epsilon^{mn}\bar{d}_{m}\bar{d}_{n}$ (with $\epsilon_{12}=\epsilon^{12}=+1$), chirality implies
\begin{equation}
d^{2}\bar{d}^{2}\phi^{a} = 8(\partial^{+})^{2}\phi^{a}, \qquad \bar{d}^{2}d^{2}\bar{\phi}^{a} = 8(\partial^{+})^{2}\bar{\phi}^{a}.
\label{eq:N2_d2d2}
\end{equation}
The $\mathcal{N}=2$ Hamiltonian reads
\begin{align}
\mathcal{H}_{\mathcal{N}=2} &= \int d^{3}x\,d^{4}\theta \Bigg[ -4\bar{\phi}^{a}\del\delb\phi^{a} + 8g f^{abc}\bigl(\partial^{+}\phi^{a}\,\bar{\phi}^{b}\,\delb\phi^{c} + \partial^{+}\bar{\phi}^{a}\,\phi^{b}\,\del\bar{\phi}^{c}\bigr) \nn \\
&\qquad\qquad\qquad - 2g^2 f^{abc} f^{ade}\frac{d^{2}}{\partial^{+}}\bigl(\partial^{+}\phi^{b}\bar{\phi}^{c}\bigr)\frac{\bar{d}^{2}}{\partial^{+}}\bigl(\partial^{+}\bar{\phi}^{d}\phi^{e}\bigr) \Bigg].
\label{eq:N2_H}
\end{align}
\vskip 0.3cm
\ndt Equation~\eqref{eq:N2_H} takes an exact quadratic form
\begin{equation}
\mathcal{H}_{\mathcal{N}=2} = -2\int d^{3}x\,d^{4}\theta\,\overline{\mathcal{V}}^{a}\mathcal{V}^{a},
\label{eq:N2_qf}
\end{equation}
where $\mathcal{V}^{a}$ is the chiral bosonic superfield
\begin{equation}
\mathcal{V}^{a} = \frac{1}{2}d^{2}\frac{\del}{\partial^{+}}\bar{\phi}^{a} + g f^{abc}\frac{d^{2}}{\partial^{+}}\bigl(\partial^{+}\phi^{b}\bar{\phi}^{c}\bigr),
\label{eq:N2_V}
\end{equation}
and $\overline{\mathcal{V}}^{a}$ is the corresponding anti-chiral superfield
\begin{equation}
\overline{\mathcal{V}}^{a} = \frac{1}{2}\bar{d}^{2}\frac{\delb}{\partial^{+}}\phi^{a} + g f^{abc}\frac{\bar{d}^{2}}{\partial^{+}}\bigl(\partial^{+}\bar{\phi}^{b}\phi^{c}\bigr).
\end{equation}
The overall minus sign in \eqref{eq:N2_qf}, combined with the Berezin integration convention \eqref{eq:berezin_conv}, ensures that \eqref{eq:N2_qf} reproduces the sign and normalization of the component Hamiltonian \eqref{eq:4d_qf} in the pure Yang-Mills sector. Expanding \eqref{eq:N2_qf}, integrating $d^{2}$ (or $\bar{d}^{2}$) by parts, applying \eqref{eq:N2_d2d2} and using cyclic symmetry of $f^{abc}$ in the cubic cross terms reproduces \eqref{eq:N2_H}.

\subsection{Comparison with $\mathcal{N}=4$ and dynamical supersymmetry}

\ndt Together with the $\mathcal{N}=0$ result, equations \eqref{eq:N1_W} and \eqref{eq:N2_V} show that pure Yang-Mills theory and the $\mathcal{N}=1,2$ super Yang-Mills theories in four dimensions admit exact quadratic form Hamiltonians in the light-cone formulation, even though they lack the self-conjugacy (``inside-out'') constraint that was argued in~\cite{ABM} to be necessary for supersymmetric quadratic forms. In particular, for $\mathcal{N}=1,2$, the square-root superfields follow a common pattern
\begin{equation}
\mathcal{X}_{(\mathcal{N})}^{a} \;\sim\; d^{\mathcal{N}}\!\left(\frac{\del}{\partial^{+}}\bar{\phi}^{a} + \mathcal{O}(g)\right),
\end{equation}
with the $\mathcal{N}=0$ operator $\mathcal{D}\bar{A}^{a} = \partial\bar{A}^{a} + \mathcal{O}(g)$ corresponding to the bosonic limit with no Grassmann derivatives. In each of these cases, the square-root field is chiral and carries Grassmann parity $(-1)^{\mathcal{N}}$ (bosonic for $\mathcal{N}=0,2$ and fermionic for $\mathcal{N}=1$).

\vskip 0.3cm
\ndt Whether these non-maximal square-root superfields admit a direct interpretation in terms of dynamical supersymmetry transformations is not determined here, and the situation differs across $\mathcal{N}$:
\begin{itemize}
\item In $\mathcal{N}=1$, the free dynamical supercharge acts through the kinematical operators $q = -\frac{\partial}{\partial\bar{\theta}} + \frac{i}{\sqrt{2}}\theta\partial^{+}$ and $\bar{q} = \frac{\partial}{\partial\theta} - \frac{i}{\sqrt{2}}\bar{\theta}\partial^{+}$, which differ from $d$ and $\bar{d}$ only by the sign of the $\theta\partial^{+}$ term. Consequently, the free dynamical variation $\frac{\del}{\partial^{+}}q\bar{\phi}^{a}$ differs from the free part of $\mathcal{W}^{a}$ only by a term proportional to $\theta\del\bar{\phi}^{a}$ (and analogously for $\overline{\mathcal{W}}^{a}$). Under the classical $U(1)_{R}$ symmetry, $\mathcal{W}^{a}$ is charged like the gaugino.
\item In $\mathcal{N}=2$, $\mathcal{V}^{a}$ is bosonic and transforms as an $SU(2)_{R}$ singlet. This rules out identifying $\mathcal{V}^{a}$ with a \emph{single} dynamical supersymmetry variation $\delta_{Q_{-}}\phi^{a}$ (which is fermionic and an $SU(2)_{R}$ doublet), though it does not by itself exclude a composite double variation of the form $\epsilon_{mn}\delta^{m}\delta^{n}\bar{\phi}^{a}$.
\end{itemize}

\ndt The maximally supersymmetric $\mathcal{N}=4$ theory stands apart because of the inside-out constraint relating the chiral superfield to its conjugate
\begin{equation}
\overline{\Phi}^{a} \propto \frac{\bar{d}^{4}}{(\partial^{+})^{2}}\Phi^{a}.
\end{equation}
This self-conjugacy condition packages all physical helicities into a single superfield $\Phi^{a}$, allowing the $\mathcal{N}=4$ Hamiltonian to be written as a quadratic form built from the dynamical supersymmetry variations $\delta_{Q_{-}}^{m}\Phi^{a}$ contracted over the $SU(4)_{R}$ index $m=1,\ldots,4$~\cite{ABKR} (which is distinct from writing the Hamiltonian as an anticommutator of dynamical supercharges). In the $\mathcal{N}=1,2$ theories, $\phi^{a}$ and $\bar{\phi}^{a}$ are not related by an inside-out constraint; the quadratic form structure survives, but its square root is no longer directly identified with a dynamical supersymmetry variation. Table~\ref{tab:sym_summary} summarizes this comparison across four-dimensional Yang-Mills theories.

\begin{table}[h]
\centering
\small
\setlength{\tabcolsep}{5pt}
\renewcommand{\arraystretch}{1.25}
\begin{tabular}{lcccc}
\hline
Theory & Square-root field & Grassmann parity & R-symmetry rep. & Dynamical SUSY \\
\hline
$\mathcal{N}=0$ & $\mathcal{D}\bar{A}^{a}$ & Bosonic & --- & None \\
$\mathcal{N}=1$ & $\mathcal{W}^{a}$ & Fermionic & Classical $U(1)_{R}$ charged & Not determined here \\
$\mathcal{N}=2$ & $\mathcal{V}^{a}$ & Bosonic & $SU(2)_{R}$ singlet & Not a single $\delta_{Q_{-}}$ (open) \\
$\mathcal{N}=4$ & $\delta_{Q_{-}}^{m}\Phi^{a}$ & Fermionic & $\mathbf{4}$ of $SU(4)_{R}$ & Direct identification~\cite{ABKR} \\
\hline
\end{tabular}
\caption{Comparison of the square-root structures in four-dimensional pure and supersymmetric Yang-Mills theories.}
\label{tab:sym_summary}
\end{table}

\vskip 0.3cm
\ndt It would be interesting to investigate whether these quadratic-form operators provide a starting point for the construction of Nicolai maps, and how the corresponding functional Jacobians are related to the fermionic determinants of the supersymmetric theories~\cite{BhavePant,ALMNPP,LechtenfeldLC}.

\section{Gravity Hamiltonian as a Square}
\label{sec:gravity}

\ndt Having analyzed quadratic form structures in Yang-Mills theories, it is natural to ask to what extent the same property holds for pure gravity in four dimensions. Starting from the Einstein-Hilbert action
\begin{equation}
S_{\mathrm{EH}} = \frac{1}{2\kappa^2}\int d^{4}x\sqrt{-g}\,\mathcal{R}, \qquad \kappa^2 = 8\pi G,
\end{equation}
one imposes the light-cone gauge conditions $g_{--} = g_{-i} = 0$ ($i=1,2$) and parametrizes the remaining metric components as $g_{+-} = -e^{\phi}$ and $g_{ij} = e^{\psi}\gamma_{ij}$, where $\gamma_{ij}$ is real, symmetric, and unimodular~\cite{ScherkSchwarz,BCL}. The constraint equation $R_{--}=0$ is solved by the fourth gauge choice $\phi = \frac{\psi}{2}$, yielding
\begin{equation}
\psi = \frac{1}{4}\invdel[2]\bigl(\delm\gamma^{ij}\delm\gamma_{ij}\bigr).
\label{eq:grav_psi}
\end{equation}
Eliminating the remaining unphysical metric components through $R_{-i}=0$ produces a closed-form light-cone action~\cite{ScherkSchwarz,BCL,ABHS}
\begin{align}
S &= \frac{1}{2\kappa^2}\int d^{4}x\,\biggl[ e^{\psi}\Bigl(2\partial_{+}\delm\phi + \partial_{+}\delm\psi - \frac{1}{2}\partial_{+}\gamma^{ij}\delm\gamma_{ij}\Bigr) \nn \\
&\quad - e^{\phi}\gamma^{ij}\Bigl(\partial_i\partial_j\phi + \frac{1}{2}\partial_i\phi\partial_j\phi - \partial_i\phi\partial_j\psi - \frac{1}{4}\partial_i\gamma^{kl}\partial_j\gamma_{kl} + \frac{1}{2}\partial_i\gamma^{kl}\partial_k\gamma_{jl}\Bigr) \nn \\
&\quad - \frac{1}{2}e^{\phi-2\psi}\gamma^{ij}\invdel R_i\,\invdel R_j \biggr],
\label{eq:grav_closed_action}
\end{align}
with
\begin{equation}
R_i = e^{\psi}\Bigl(\frac{1}{2}\delm\gamma^{jk}\partial_i\gamma_{jk} - \delm\partial_i\phi - \delm\partial_i\psi + \partial_i\phi\delm\psi\Bigr) + \partial_k\bigl(e^{\psi}\gamma^{jk}\delm\gamma_{ij}\bigr).
\label{eq:grav_Ri}
\end{equation}
Parametrizing $\gamma_{ij} = \bigl(e^{\sqrt{2}\kappa H}\bigr)_{ij}$, where $H$ is a real, symmetric, traceless $2\times 2$ matrix built from the two physical helicity $\pm 2$ graviton fields $h$ and $\bar{h}$, expresses the action purely in terms of physical degrees of freedom, yielding an infinite perturbative expansion in $\kappa$ (unlike Yang-Mills theory, which terminates at four points)~\cite{ABHS,AnanthBhaveRaj}. Because light-cone time derivatives $\partial_{+}$ appear linearly in \eqref{eq:grav_closed_action}, the $\partial_{+}$-dependent terms in the even-point vertices can be eliminated order by order through perturbative field redefinitions---beginning at $\mathcal{O}(\kappa^2)$---before reading off the Hamiltonian~\cite{BCL,ABHS,AnanthBhaveRaj}.

\vskip 0.3cm
\ndt Up to quartic order ($\mathcal{O}(\kappa^2)$), the resulting light-cone Hamiltonian reads~\cite{ABHS} (see eq.~(3.1) of the published version of~\cite{ABMMS}, which is eq.~(30) of arXiv:1702.06261)
\begin{align}
\mathcal{H} &= \int d^{3}x\,\Biggl[ \del\hb\,\delb h
- 2\k\,\hb\,\delm[2]\!\left(-h\,\frac{\delb[2]}{\delm[2]}h + \frac{\delb}{\delm}h\,\frac{\delb}{\delm}h\right)
- 2\k\,h\,\delm[2]\!\left(-\hb\,\frac{\del[2]}{\delm[2]}\hb + \frac{\del}{\delm}\hb\,\frac{\del}{\delm}\hb\right) \nn \\
&\quad - 4\k^{2}\Biggl\{ -2\,\invdel[2]\!\left(\frac{\delb}{\delm}h\,\delm[3]\hb - h\,\delm[2]\delb\hb\right)\invdel[2]\!\left(\frac{\del}{\delm}\hb\,\delm[3]h - \hb\,\delm[2]\del h\right) \nn \\
&\qquad + \invdel[2]\!\left(\delb h\,\delm[2]\hb - \delm h\,\delm\delb\hb\right)\invdel[2]\!\left(\del\hb\,\delm[2]h - \delm\hb\,\delm\del h\right) \nn \\
&\qquad + \invdel\bigl(\delb h\,\delm\hb - \delm h\,\delb\hb\bigr)\invdel\bigl(\del\hb\,\delm h - \delm\hb\,\del h\bigr) \nn \\
&\qquad - 3\,\invdel\bigl(\delb h\,\delm\hb\bigr)\invdel\bigl(\delm h\,\del\hb\bigr)
+ 3\,\invdel\bigl(\delm h\,\delm\hb\bigr)\invdel\bigl(\delb h\,\del\hb\bigr) \nn \\
&\qquad + \left(\invdel[2]\bigl(\delm h\,\delm\hb\bigr) - h\hb\right)\!\left(\delb h\,\del\hb + \del h\,\delb\hb - \delm h\,\frac{\del\delb}{\delm}\hb - \delm\hb\,\frac{\del\delb}{\delm}h\right) \Biggr\} \Biggr] + \mathcal{O}(\k^{3}).
\label{eq:grav_H_k2}
\end{align}

\vskip 0.3cm
\ndt Remarkably, this Hamiltonian up to $\mathcal{O}(\kappa^2)$ can be expressed as a single quadratic form~\cite{ABHS,ABMMS},
\begin{equation}
\mathcal{H} = \int d^{3}x\,\mathcal{D}\bar{h}\,\bar{\mathcal{D}}h,
\label{eq:grav_qf}
\end{equation}
where $\bar{\mathcal{D}}h$ is the complex conjugate of $\mathcal{D}\bar{h}$.

\vskip 0.3cm
\ndt Throughout the remainder of this section, we expand both the Hamiltonian and the square-root operator in powers of the coupling $\kappa$
\begin{equation}
\mathcal{H} = \sum_{m \ge 0}\kappa^{m}\mathcal{H}^{(m)},
\qquad
\mathcal{D}\bar{h} = \sum_{m \ge 0}\kappa^{m}(\mathcal{D}\bar{h})^{(m)},
\label{eq:grav_expansions}
\end{equation}
so that $\mathcal{H}^{(m)}$ denotes the $(m+2)$-point contribution and $(\mathcal{D}\bar{h})^{(m)}$ contains $m+1$ fields. In this notation, $(\mathcal{D}\bar{h})^{(0)} = \partial\bar{h}$, the leading interaction term reads
\begin{equation}
(\mathcal{D}\bar{h})^{(1)} = 2\,\invdel[2]\Bigl(\frac{\bar{\partial}}{\delm}h\,\delm[3]\bar{h} - h\,\delm[2]\bar{\partial}\bar{h}\Bigr),
\label{eq:grav_Dh_leading}
\end{equation}
and the explicit $\mathcal{O}(\kappa^2)$ contribution $(\mathcal{D}\bar{h})^{(2)}$ matching $\mathcal{H}^{(2)}$ in \eqref{eq:grav_H_k2} has been constructed in~\cite{ABMMS}.

\subsection{A criterion for extending the quadratic form to quintic order}

\ndt Whether the single quadratic form \eqref{eq:grav_qf} persists at quintic ($\mathcal{O}(\kappa^3)$) and higher orders---with $\mathcal{D}\bar{h}$ carrying a single transverse derivative and no inverse transverse derivatives---remains an open question. Structurally, the quintic Hamiltonian~\cite{AnanthQuintic} has the form
\begin{equation}
\mathcal{H}^{(3)} \sim \partial^{2}\bar{h}^{3}h^{2} + \mathrm{c.c.},
\label{eq:grav_H5_struct}
\end{equation}
where the complex conjugate sector is $\bar{\partial}^{2}h^{3}\bar{h}^{2}$.

\vskip 0.3cm
\ndt To test whether $\mathcal{H}^{(3)}$ fits into \eqref{eq:grav_qf} for a fixed choice of lower-order operators $(\mathcal{D}\bar{h})^{(1)}$ and $(\mathcal{D}\bar{h})^{(2)}$ expressed in the same field variables as the quintic Hamiltonian $\mathcal{H}^{(3)}$, we isolate the $\mathcal{O}(\kappa^3)$ contribution already generated by those lower-order operators,
\begin{equation}
\int d^{3}x\,\Bigl[(\mathcal{D}\bar{h})^{(2)}(\bar{\mathcal{D}}h)^{(1)} + \mathrm{c.c.}\Bigr].
\label{eq:grav_H5_cross}
\end{equation}
If the quadratic form holds at $\mathcal{O}(\kappa^3)$, subtracting \eqref{eq:grav_H5_cross} from $\mathcal{H}^{(3)}$ must leave a remainder $R^{(3)}$ produced by a new piece $(\mathcal{D}\bar{h})^{(3)}$ multiplying the leading term $\bar{\partial}h$ (plus its complex conjugate)
\begin{equation}
R^{(3)} \equiv \mathcal{H}^{(3)} - \int d^{3}x\,\Bigl[(\mathcal{D}\bar{h})^{(2)}(\bar{\mathcal{D}}h)^{(1)} + \mathrm{c.c.}\Bigr]
\stackrel{?}{=} \int d^{3}x\,\Bigl[(\bar{\partial}h)\,(\mathcal{D}\bar{h})^{(3)} + \mathrm{c.c.}\Bigr].
\label{eq:grav_H5_test}
\end{equation}

\vskip 0.3cm
\ndt This imposes a sharp criterion on $R^{(3)}$: every term in the $\bar{\partial}^{2}h^{3}\bar{h}^{2}$ sector must be brought into the form
\begin{equation}
(\bar{\partial}h)\,F + \mathrm{c.c.},
\end{equation}
where $F$ is a four-graviton expression carrying a single $\bar{\partial}$ derivative, which then directly determines $(\mathcal{D}\bar{h})^{(3)}$. No residual terms of the type
\begin{equation}
(\bar{\partial}\bar{h})\,F' + \mathrm{c.c.}
\end{equation}
with $F'$ free of $\delb h$ are allowed. Although such $(\bar{\partial}\bar{h})\,F'$ terms generically appear in the explicit quintic vertex~\cite{AnanthQuintic}, they must either cancel against \eqref{eq:grav_H5_cross} or be mapped---via integration by parts and algebraic identities---into the $(\bar{\partial}h)\,F$ form. The criterion depends on the choice of the lower-order square-root operators and on the field variables used to express the Hamiltonian, including the perturbative field redefinitions used to remove $\partial_+$ derivatives. An obstruction found for one such choice need not exclude a quadratic form in another.

\vskip 0.3cm
\subsection*{Dimensional reduction to three dimensions}

\ndt It is illuminating to contrast this four-dimensional criterion with the three-dimensional reduction obtained by setting $\partial = \bar{\partial}$ (retaining both scalar degrees of freedom $h$ and $\bar{h}$, unlike pure three-dimensional Einstein gravity which has no local propagating modes). In four dimensions, four first-derivative structures can appear---$\partial h$, $\bar{\partial}h$, $\partial\bar{h}$, and $\bar{\partial}\bar{h}$---whereas the leading operators $(\bar{\mathcal{D}}h)^{(0)} = \bar{\partial}h$ and $(\mathcal{D}\bar{h})^{(0)} = \partial\bar{h}$ supply only two of them, leaving $\partial h$ and $\bar{\partial}\bar{h}$ as potential obstructions to factorization.

\vskip 0.3cm
\ndt Setting $\partial = \bar{\partial}$ reduces the four-dimensional light-cone Hamiltonian to three dimensions and leaves only two first-derivative structures, $\partial h$ and $\partial\bar{h}$, both of which are already present in $(\bar{\mathcal{D}}h)^{(0)}$ and $(\mathcal{D}\bar{h})^{(0)}$. Because the four-dimensional Hamiltonian takes the quadratic form \eqref{eq:grav_qf} through $\mathcal{O}(\kappa^{2})$~\cite{ABHS,ABMMS}, its three-dimensional reduction automatically remains a quadratic form at least through $\mathcal{O}(\kappa^{2})$, with the reduced operators $(\mathcal{D}\bar{h})^{(r)}$ ($r = 0,1,2$) each carrying a single $\partial$ derivative and no inverse transverse derivatives $1/\partial$. One can extend this quadratic form recursively to all orders in $\kappa$, given that the Hamiltonian at every order is real, carries exactly two transverse derivatives and is free from inverse transverse derivatives.

\vskip 0.3cm
\ndt Given the operators $(\mathcal{D}\bar{h})^{(r)}$ through order $\kappa^{m-1}$, each carrying a single $\partial$ derivative and no $1/\partial$, we define the order-$\kappa^{m}$ remainder
\begin{equation}
R^{(m)} \equiv \mathcal{H}^{(m)} - \int d^{2}x \sum_{r=1}^{m-1} (\mathcal{D}\bar{h})^{(r)}(\bar{\mathcal{D}}h)^{(m-r)}.
\end{equation}
Because $R^{(m)}$ is real and carries strictly two $\partial$ derivatives in every term (any $\partial^{2}h$ or $\partial^{2}\bar{h}$ factor can be reduced to two first-derivative factors by integrating one $\partial$ by parts, and any longitudinal operators acting on a $\partial h$ or $\partial\bar{h}$ factor can be integrated by parts onto the rest of the integrand), it can always be written as
\begin{equation}
R^{(m)} = \int d^{2}x\,\Bigl[(\partial h)\,F^{(m)} + (\partial\bar{h})\,\bar{F}^{(m)}\Bigr],
\end{equation}
where $F^{(m)}$ carries a single $\partial$ derivative and no $1/\partial$. Identifying $(\mathcal{D}\bar{h})^{(m)} = F^{(m)}$ completes the construction at order $\kappa^{m}$. Note that this recursion is largely kinematical, relying on the reality and two-derivative structure of the reduced vertices rather than on detailed gravitational dynamics. Under these assumptions, the dimensionally reduced Hamiltonian admits a quadratic form to all orders in $\kappa$. The absence of an analogous obstruction in the reduced theory is consistent with, but does not establish, the possibility that an obstruction in four dimensions involves the distinction between $\partial$ and $\bar{\partial}$.

\subsection{All-order structure of $\mathcal{D}\bar{h}$}

\ndt If the single quadratic form \eqref{eq:grav_qf} survives to all orders in perturbation theory, the schematic form of $\mathcal{D}\bar{h}$ is tightly constrained by the helicity structure of graviton vertices~\cite{AnanthBhaveRaj}. With helicity assignments $h\,(+2)$, $\bar{h}\,(-2)$, $\partial\,(+1)$, and $\bar{\partial}\,(-1)$, every interaction vertex in $\mathcal{H}$ carries exactly two transverse derivatives: even-point vertices ($2p$ fields) have the structure $\partial\bar{\partial}\,h^{p}\bar{h}^{p}$, while odd-point vertices ($2p+1$ fields) have the structure $\bar{\partial}^{2}h^{p+1}\bar{h}^{p} + \partial^{2}h^{p}\bar{h}^{p+1}$~\cite{AnanthBhaveRaj}.

\vskip 0.3cm
\ndt Since $(\mathcal{D}\bar{h})^{(0)} = \partial\bar{h}$ carries helicity $-1$, matching the two-derivative structure of $\mathcal{H}$ without introducing inverse transverse derivatives requires every term in $\mathcal{D}\bar{h}$ to contain strictly one transverse derivative ($\partial$ or $\bar{\partial}$) at every order in $\kappa$. Consequently, the field content and derivative type are fixed at every order
\begin{align}
\mathcal{D}\bar{h} &\sim \partial\bar{h} + \kappa\,\bar{\partial}\,h\bar{h} + \kappa^{2}\,\partial\,h\bar{h}^{2} + \kappa^{3}\,\bar{\partial}\,h^{2}\bar{h}^{2} + \cdots \nn \\
&\quad + \kappa^{2n}\,\partial\,h^{n}\bar{h}^{n+1} + \kappa^{2n+1}\,\bar{\partial}\,h^{n+1}\bar{h}^{n+1} + \cdots,
\label{eq:grav_Dh_all_orders}
\end{align}
where $\delm$ and $\invdel$ operators distributed among the fields are suppressed. Even orders $\kappa^{2n}$ carry a single $\partial$ with field content $h^{n}\bar{h}^{n+1}$, while odd orders $\kappa^{2n+1}$ carry a single $\bar{\partial}$ with field content $h^{n+1}\bar{h}^{n+1}$. Multiplying \eqref{eq:grav_Dh_all_orders} by its complex conjugate $\bar{\mathcal{D}}h$ reproduces the even- and odd-point helicity structures of $\mathcal{H}$ at every order.

\vskip 0.3cm
\ndt Two physical motivations make the study of these quadratic form structures particularly compelling. First, the leading interaction piece $(\mathcal{D}\bar{h})^{(1)}$ in \eqref{eq:grav_Dh_leading} exhibits kinematic structures closely parallel to three-point Yang-Mills interactions, where $\frac{\delb}{\delm}$ is antisymmetrized over two fields. If the quadratic form persists to all orders with a transversely local square-root operator, the restriction to a single transverse derivative makes it natural to ask whether these operators encode aspects of the Yang-Mills kinematic algebra~\cite{BCJ,BCJ2010,BCJReview,MonteiroOConnell}.

\vskip 0.3cm
\ndt Second, higher-point interaction vertices in light-cone gravity rapidly become too cumbersome to derive and manipulate directly (the five-point vertex spans an entire page~\cite{AnanthQuintic}, and the six-point vertex runs to two pages~\cite{AnanthBhaveRaj}). Checking \eqref{eq:grav_qf} manually order by order against expanded vertices is therefore neither practical nor the ultimate goal. Instead, the real objective is to establish the quadratic form to all orders directly from the closed-form light-cone action~\eqref{eq:grav_closed_action}---for example, through its decomposition into odd- and even-point sectors with systematic time-derivative removal---and use it to generate higher-point interactions. Deriving $\mathcal{D}\bar{h}$ directly from the light-cone Poincar\'e algebra would be a key ingredient in such a construction.

\vskip 0.3cm
\ndt Finally, it would be of great interest to extend this analysis to maximal supergravity theories in various spacetime dimensions~\cite{Bern5Loop,HohmSamtleben1,Ananth:2025ubx}, both to illuminate their connection with gauge theories and to study the non-linear exceptional symmetries underlying their improved ultraviolet behavior.

\section*{Acknowledgements}
\ndt The authors used AI language models (Claude, ChatGPT and Gemini) to assist with analytical and numerical cross-checks, identify relevant literature, and improve the presentation of the manuscript. The authors take full responsibility for the scientific results and the final content of the manuscript.

\appendix
\section{Proof of the Higher-Dimensional Quadratic Form \eqref{eq:even_d_qf}}
\label{app:allN_proof}

\ndt Here we show that for any even dimension $d=2N+2$ ($N\ge 2$) and any compact gauge group with totally antisymmetric structure constants $f^{abc}$, the complex quadratic form \eqref{eq:even_d_qf} matches the real-variable Yang-Mills Hamiltonian \eqref{eq:cov_sum_squares} directly.

\vskip 0.3cm
\ndt Substituting $B_{m}^{a} = \frac{1}{\sqrt{2}}(A_{2m-1}^{a}+iA_{2m}^{a})$ and $\partial_{m} = \frac{1}{\sqrt{2}}(\partial_{2m-1}+i\partial_{2m})$ ($m=1,\ldots,N$) into $\mathcal{P}^{a} = \partial_{m}\bar{B}_{m}^{a} + g f^{abc}\invdel(B_{m}^{b}\delm\bar{B}_{m}^{c})$ and separating real and imaginary parts yields
\begin{align}
2\mathcal{P}^{a} &= \sum_{m=1}^{N}\Bigl[\partial_{2m-1}A_{2m-1}^{a} + \partial_{2m}A_{2m}^{a} + g f^{abc}\invdel\bigl(A_{2m-1}^{b}\delm A_{2m-1}^{c} + A_{2m}^{b}\delm A_{2m}^{c}\bigr)\Bigr] \nn \\
&\quad - i\sum_{m=1}^{N}\Bigl[\partial_{2m-1}A_{2m}^{a} - \partial_{2m}A_{2m-1}^{a} + g f^{abc}\invdel\bigl(A_{2m-1}^{b}\delm A_{2m}^{c} - A_{2m}^{b}\delm A_{2m-1}^{c}\bigr)\Bigr].
\end{align}
Using $f^{abc} = -f^{acb}$, the interaction piece in the real part equals $-g S^{a}$, while in the imaginary part $f^{abc}(A_{2m-1}^{b}\delm A_{2m}^{c} - A_{2m}^{b}\delm A_{2m-1}^{c}) = f^{abc}\delm(A_{2m-1}^{b}A_{2m}^{c})$, so $\invdel$ cancels $\delm$ and gives $g f^{abc}A_{2m-1}^{b}A_{2m}^{c}$. Thus
\begin{equation}
2\mathcal{P}^{a} = \bigl(\partial_{i}A_{i}^{a} - g S^{a}\bigr) - i\sum_{m=1}^{N} F_{2m-1,2m}^{a},
\end{equation}
which gives
\begin{equation}
2\bar{\mathcal{P}}^{a}\mathcal{P}^{a} = \frac{1}{2}\bigl(\partial_{i}A_{i}^{a} - g S^{a}\bigr)^{2} + \frac{1}{2}\sum_{m=1}^{N}\bigl(F_{2m-1,2m}^{a}\bigr)^{2} + \sum_{1\le m < n \le N} F_{2m-1,2m}^{a}F_{2n-1,2n}^{a}.
\label{eq:app_P_sq}
\end{equation}
Similarly, expanding the complex field strengths $\mathcal{F}_{mn}^{a} = \partial_{m}B_{n}^{a} - \partial_{n}B_{m}^{a} + g f^{abc}B_{m}^{b}B_{n}^{c}$ ($m<n$) in real components gives
\begin{equation}
2\mathcal{F}_{mn}^{a} = \bigl(F_{2m-1,2n-1}^{a} - F_{2m,2n}^{a}\bigr) + i\bigl(F_{2m-1,2n}^{a} + F_{2m,2n-1}^{a}\bigr),
\end{equation}
and hence
\begin{align}
2\bar{\mathcal{F}}_{mn}^{a}\mathcal{F}_{mn}^{a} &= \frac{1}{2}\Bigl[\bigl(F_{2m-1,2n-1}^{a}\bigr)^{2} + \bigl(F_{2m,2n}^{a}\bigr)^{2} + \bigl(F_{2m-1,2n}^{a}\bigr)^{2} + \bigl(F_{2m,2n-1}^{a}\bigr)^{2}\Bigr] \nn \\
&\quad - F_{2m-1,2n-1}^{a}F_{2m,2n}^{a} + F_{2m-1,2n}^{a}F_{2m,2n-1}^{a}.
\label{eq:app_F_sq}
\end{align}

\vskip 0.3cm
\ndt Adding \eqref{eq:app_P_sq}, which appears once, to \eqref{eq:app_F_sq} summed over $1 \le m < n \le N$ reproduces every term in \eqref{eq:cov_sum_squares}, leaving only the cross terms
\begin{equation}
\mathcal{H}_{2N+2} - \mathcal{H} = \sum_{1\le m < n \le N}\int d^{2N+1}x\,\Bigl(F_{2m-1,2m}^{a}F_{2n-1,2n}^{a} - F_{2m-1,2n-1}^{a}F_{2m,2n}^{a} + F_{2m-1,2n}^{a}F_{2m,2n-1}^{a}\Bigr).
\label{eq:app_diff}
\end{equation}
For each fixed pair $m < n$, taking $\alpha,\beta,\gamma,\delta \in \{2m-1, 2m, 2n-1, 2n\}$ with $\epsilon^{2m-1,2m,2n-1,2n}=+1$, the $(m,n)$ integrand is simply $\frac{1}{8}\epsilon^{\alpha\beta\gamma\delta}F_{\alpha\beta}^{a}F_{\gamma\delta}^{a}$, which is a standard total derivative (using the Jacobi identity at $\mathcal{O}(g^2)$)
\begin{equation}
\frac{1}{8}\,\epsilon^{\alpha\beta\gamma\delta}\,F_{\alpha\beta}^{a}F_{\gamma\delta}^{a}
= \partial_{\alpha}\!\left[\frac{1}{2}\,\epsilon^{\alpha\beta\gamma\delta}\left(A_{\beta}^{a}\partial_{\gamma}A_{\delta}^{a} + \frac{g}{3}f^{abc}A_{\beta}^{a}A_{\gamma}^{b}A_{\delta}^{c}\right)\right].
\end{equation}
Under standard vanishing boundary conditions at transverse infinity, every term in \eqref{eq:app_diff} integrates to zero, establishing $\mathcal{H}_{2N+2} = \mathcal{H}$ for all $N \ge 2$. This equivalence assumes boundary conditions for which the integrated transverse topological densities vanish, as is the case in the perturbative, topologically trivial sector considered in this work; in a sector with non-trivial transverse gauge-field configurations, the two forms could differ by boundary contributions. Setting $A_{2N}^{a}=0$ and $\partial_{2N}=0$ immediately recovers the odd-dimensional case $d=2N+1$.

\section{Matching the $\mathcal{N}=2$ and $\mathcal{N}=1$ Light-Cone Superspace Hamiltonians}
\label{app:susy_matching}

\ndt Here we show how the $\mathcal{N}=2$ Hamiltonian \eqref{eq:N2_H} matches the formulation of Brink and Tollst\'en~\cite{BT}, and how the $\mathcal{N}=1$ Hamiltonian \eqref{eq:N1_H} follows directly from \eqref{eq:N2_H} via their truncation procedure (see also~\cite{BDKM1,BDKM2}).

\subsection*{Matching $\mathcal{H}_{\mathcal{N}=2}$ to Brink and Tollst\'en~\cite{BT}}

\ndt Eq.~(3.4) of~\cite{BT} is the light-cone action (a Lagrangian density, with kinetic term $-2\bar{\phi}\,\Box\phi$ and $\Box = 2\del\delb - 2\delp\delm$). Setting the adjoint Wess-Zumino superfield $\Psi_{\mathrm{WZ}} = 0$ (denoted $\psi$ in~\cite{BT}), and taking the Hamiltonian to be minus the part of the Lagrangian that contains no light-cone time derivative $\delp$ (the complex conjugate in~(3.4) supplies the second cubic term), gives the light-cone Hamiltonian for pure $\mathcal{N}=2$ super Yang-Mills theory
\begin{align}
\mathcal{H}_{\mathrm{BT}} &= \int d^{3}x\,d^{2}\theta_{\mathrm{BT}}\,d^{2}\bar{\theta}_{\mathrm{BT}} \Bigg[ 4\bar{\phi}_{\mathrm{BT}}^{a}\del\delb\phi_{\mathrm{BT}}^{a} - 4g_{\mathrm{BT}} f^{abc}\bigl(\partial^{+}\phi_{\mathrm{BT}}^{a}\,\bar{\phi}_{\mathrm{BT}}^{b}\,\delb\phi_{\mathrm{BT}}^{c} + \partial^{+}\bar{\phi}_{\mathrm{BT}}^{a}\,\phi_{\mathrm{BT}}^{b}\,\del\bar{\phi}_{\mathrm{BT}}^{c}\bigr) \nn \\
&\qquad\qquad\qquad + \frac{g_{\mathrm{BT}}^{2}}{2} f^{abc} f^{ade}\frac{d^{2}}{\partial^{+}}\bigl(\partial^{+}\phi_{\mathrm{BT}}^{b}\bar{\phi}_{\mathrm{BT}}^{c}\bigr)\frac{\bar{d}^{2}}{\partial^{+}}\bigl(\partial^{+}\bar{\phi}_{\mathrm{BT}}^{d}\phi_{\mathrm{BT}}^{e}\bigr) \Bigg].
\label{eq:app_BT_H}
\end{align}
As shown in Sec.~4 of~\cite{BT}, this theory is unique within the assumptions of their light-cone super-Poincar\'e construction (demanding $\mathcal{N}=2$ supersymmetry and allowing only $1/\partial^{+}$ non-localities).

\vskip 0.3cm
\ndt The covariant derivatives agree with ours, and so do the operators $d^{2}$ and $\bar{d}^{2}$: in~\cite{BT} (eqs.~(A.9)--(A.11)) products of derivatives are defined through the same $\epsilon$-contraction, so that $d^{2}=\epsilon_{mn}d^{m}d^{n}=2d_{1}d_{2}$ (we write $d_{1}, d_{2}$ for the individual derivatives $d^{1}, d^{2}$ here to avoid confusion with $d^2=\epsilon_{mn}d^md^n$) with $\epsilon_{12}=1$, as in \eqref{eq:N2_d2d2}. Only two conventions differ between \eqref{eq:app_BT_H} and \eqref{eq:N2_H}. First, in Appendix~A of~\cite{BT} (eqs.~(A.11)--(A.13)), Grassmann powers are defined without a $1/k!$ factor, $\theta^{k} = \epsilon_{m_{1}\cdots m_{k}}\theta^{m_{1}}\cdots\theta^{m_{k}}$, and normalized by $\int d^{k}\theta\,\theta^{k} = \int d^{k}\bar{\theta}\,\bar{\theta}^{k} = 1$. For $k=2$, this implies $\theta^{2}\bar{\theta}^{2} = 4\theta^{1}\theta^{2}\bar{\theta}_{1}\bar{\theta}_{2}$, so the measure weight on $\theta^{1}\theta^{2}\bar{\theta}_{1}\bar{\theta}_{2}$ is $1/4$. Against our Berezin measure \eqref{eq:berezin_conv}, this gives $d^{2}\theta_{\mathrm{BT}}\,d^{2}\bar{\theta}_{\mathrm{BT}} = -\frac{1}{4}\,d^{4}\theta$. 
\vskip 0.3cm
\ndt Second, comparing \eqref{eq:N2_superfield} with the component expansion in~\cite{BT} gives the superfield rescaling $\phi_{\mathrm{BT}}^{a} = 2\phi^{a}$ (and $\bar{\phi}_{\mathrm{BT}}^{a} = 2\bar{\phi}^{a}$). Substituting both into \eqref{eq:app_BT_H} multiplies the quadratic, cubic, and quartic coefficients by $(-\frac{1}{4})\cdot 2^{2} = -1$, $(-\frac{1}{4})\cdot 2^{3} = -2$, and $(-\frac{1}{4})\cdot 2^{4} = -4$, respectively:
\begin{equation}
\bigl(4,\; -4g_{\mathrm{BT}},\; \tfrac{1}{2}g_{\mathrm{BT}}^{2}\bigr) \;\longrightarrow\; \bigl(-4,\; 8g_{\mathrm{BT}},\; -2g_{\mathrm{BT}}^{2}\bigr),
\end{equation}
reproducing \eqref{eq:N2_H} identically with $g_{\mathrm{BT}} = g$.

\subsection*{$\mathcal{N}=1$ truncation of $\mathcal{H}_{\mathcal{N}=2}$}

\ndt Following the truncation method of~\cite{BT} (Secs.~2--3) as applied to $\mathcal{N}=2 \to \mathcal{N}=1$ in~\cite{BDKM1} (eqs.~(2.6)--(2.11)) and~\cite{BDKM2} (eqs.~(2.8), (2.14)--(2.16)), we eliminate the second Grassmann pair $(\theta^{2},\bar{\theta}_{2})$. With $d^{2} = 2d_{1}d_{2}$ (using our earlier notation) and $\bar{d}^{2} = 2\bar{d}_{1}\bar{d}_{2}$, integrating over $(\theta^{2},\bar{\theta}_{2})$ with the Berezin measures \eqref{eq:berezin_conv} gives (up to total $\partial^{+}$ derivatives)
\begin{equation}
\int d^{3}x\,d^{4}\theta\,\mathcal{F} = \int d^{3}x\,d^{2}\theta\,\bigl[d_{2}\bar{d}_{2}\mathcal{F}\bigr]\Big|_{\theta^{2}=\bar{\theta}_{2}=0}.
\label{eq:app_trunc_id}
\end{equation}
Denoting the $\mathcal{N}=2$ superfield by $\phi_{(2)}^{a}$, we truncate to the $\mathcal{N}=1$ vector multiplet by setting the chiral matter superfield $\Sigma^{a} \equiv \bar{d}_{2}\phi_{(2)}^{a}\big|_{\theta^{2}=\bar{\theta}_{2}=0} = 0$ (and its conjugate $\bar{\Sigma}^{a} = d_{2}\bar{\phi}_{(2)}^{a}\big|_{\theta^{2}=\bar{\theta}_{2}=0} = 0$). Comparing \eqref{eq:N2_superfield} with the $\mathcal{N}=1$ superfield $\phi^{a}(y) = iA^{a}(y) + \theta\bar{\chi}^{a}(y)$ (identifying $\theta \equiv \theta^{1}$ and $\chi_{1}^{a} = -\chi^{a}$) then gives
\begin{equation}
\phi_{(2)}^{a}\Big|_{\theta^{2}=\bar{\theta}_{2}=0} = -\frac{i}{2\partial^{+}}\phi^{a},
\qquad
\bar{\phi}_{(2)}^{a}\Big|_{\theta^{2}=\bar{\theta}_{2}=0} = \frac{i}{2\partial^{+}}\bar{\phi}^{a}.
\label{eq:app_N1_map}
\end{equation}

\vskip 0.3cm
\ndt The truncation is most transparently performed directly on the quadratic form \eqref{eq:N2_qf}, $\mathcal{H}_{\mathcal{N}=2} = -2\int d^{3}x\,d^{4}\theta\,\overline{\mathcal{V}}^{a}\mathcal{V}^{a}$. Since $d_{2}\mathcal{V}^{a} = \bar{d}_{2}\overline{\mathcal{V}}^{a} = 0$, and every term in $\mathcal{V}^{a}$ contains $d_{2}\bar{\phi}_{(2)}$ (so that $\mathcal{V}^{a}\big|_{\theta^{2}=\bar{\theta}_{2}=0} = \overline{\mathcal{V}}^{a}\big|_{\theta^{2}=\bar{\theta}_{2}=0} = 0$ upon setting $\Sigma^{a}=\bar{\Sigma}^{a}=0$), applying \eqref{eq:app_trunc_id} leaves only
\begin{equation}
\mathcal{H}_{\mathcal{N}=2}\Big|_{\Sigma=0} = -2\int d^{3}x\,d^{2}\theta\,\bigl(d_{2}\overline{\mathcal{V}}^{a}\bigr)\bigl(\bar{d}_{2}\mathcal{V}^{a}\bigr)\Big|_{\theta^{2}=\bar{\theta}_{2}=0}.
\end{equation}
Using $d^{2} = 2d_{1}d_{2}$, $d_{2}\phi_{(2)}^{b} = 0$, and $\bar{d}_{2}d_{2}\bar{\phi}_{(2)}^{a} = -i\sqrt{2}\,\partial^{+}\bar{\phi}_{(2)}^{a}$ together with \eqref{eq:app_N1_map} (and $d_{1} \equiv d$), we find
\begin{align}
\bar{d}_{2}\mathcal{V}^{a}\Big|_{\theta^{2}=\bar{\theta}_{2}=0}
&= \bar{d}_{2}\!\left[d_{1}d_{2}\frac{\del}{\partial^{+}}\bar{\phi}_{(2)}^{a} + 2g f^{abc}\frac{d_{1}}{\partial^{+}}\bigl(\partial^{+}\phi_{(2)}^{b}\,d_{2}\bar{\phi}_{(2)}^{c}\bigr)\right]\!\Bigg|_{\theta^{2}=\bar{\theta}_{2}=0} \nn \\
&= \Bigl[i\sqrt{2}\,d_{1}\del\bar{\phi}_{(2)}^{a} + 2i\sqrt{2}\,g f^{abc}\frac{1}{\partial^{+}}\bigl(\partial^{+}\phi_{(2)}^{b}\,d_{1}\partial^{+}\bar{\phi}_{(2)}^{c}\bigr)\Bigr]\!\Bigg|_{\theta^{2}=\bar{\theta}_{2}=0} \nn \\
&= -\frac{1}{\sqrt{2}}\left[\frac{\del}{\partial^{+}}d\bar{\phi}^{a} - i g f^{abc}\frac{1}{\partial^{+}}\bigl(\phi^{b}d\bar{\phi}^{c}\bigr)\right] = -\frac{1}{\sqrt{2}}\,\mathcal{W}^{a},
\end{align}
and similarly $d_{2}\overline{\mathcal{V}}^{a}\big|_{\theta^{2}=\bar{\theta}_{2}=0} = +\frac{1}{\sqrt{2}}\,\overline{\mathcal{W}}^{a}$. Substituting both into the truncated integral yields
\begin{equation}
\mathcal{H}_{\mathcal{N}=2}\Big|_{\Sigma=0} = \int d^{3}x\,d^{2}\theta\,\overline{\mathcal{W}}^{a}\mathcal{W}^{a} = \mathcal{H}_{\mathcal{N}=1},
\end{equation}
reproducing \eqref{eq:N1_H} and its quadratic form \eqref{eq:N1_qf} with the coupling $g$ unchanged. For comparison, an alternative light-cone chiral-superfield action for $\mathcal{N}=1$ super Yang-Mills theory carrying the same nonlocal quartic structure appears in eq.~(2.7) of~\cite{Fu}, and the explicit component-field light-cone Lagrangian is given in Sec.~2 of~\cite{BhavePant}.

\end{document}